\documentclass[aps,pra,twocolumn,10pt]{revtex4-2}
\usepackage{amsmath,amssymb,graphicx}
\usepackage{xcolor}
\usepackage[bookmarks=true, pdfpagemode=UseNone]{hyperref}

\newcommand{\sub}[1]{_{\mbox{\scriptsize{#1}}}}
\newcommand{\ket}[1]{\left\vert #1 \right\rangle}

\begin{document}
\hypersetup{hidelinks}

\title{\looseness=-1 Machine-learning-assisted inverse design of domain-wall trajectories in an ultracold gas}

\author{M.~Pourzand}
\author{O.~Farion}
\author{J.M.~McGuirk}
\affiliation{Department of Physics, Simon Fraser University, Burnaby, British Columbia V5A 1S6, Canada}

\begin{abstract}
Controlling spin transport through the manipulation of magnetic domains is critical for spintronics applications and studies of transport dynamics. We demonstrate programmable control of domain-wall trajectories in an ultracold nondegenerate gas. We use a hybrid machine-learning and physics-based optimization approach to solve the inverse problem: given a specified target domain-wall trajectory, what control parameters will produce the desired dynamics? We train an ensemble of neural networks using supervised regression on simulated data generated by numerically solving a kinetic equation, thereby constructing a computationally efficient inverse mapping without explicitly learning the underlying physical equations. Solutions from the machine-learning model provide an initialization for subsequent physics-based optimization using the Nelder-Mead method. We evaluate the resulting trajectories against their targets and demonstrate the approach experimentally. We further demonstrate the versatility of the technique by using hand-drawn target trajectories, including targets that may not be exactly realizable within the available control space.
\end{abstract}

\maketitle

\section{Introduction\label{sec:intro}}
Controlling magnetic domain walls is vital for applications including fundamental studies of many-body quantum systems, spin-based memory \cite{parkin2015} and logic devices \cite{allwood2005}, and atomtronic applications \cite{amico2021}. Manipulation of domain walls has been demonstrated in solid-state systems \cite{ono1999, atkinson2003, berger1996, yamaguchi2004, hayashi2008}, degenerate atomic gases \cite{yao2022,cominotti2023}, and also in nondegenerate atomic systems \cite{graham2018,farion2026}. While domain-wall motion is controllable in many physical systems, trajectory-level control is a more demanding problem, requiring control of the domain-wall dynamics throughout its evolution. Reinforcement learning has enabled recent advances in controlling specific domain-wall behaviors in ferroelectric materials \cite{smith2024}. However, the degree to which specific domain-wall trajectories can be controllably programmed is an open question.

\looseness=-1 Ultracold atomic gases provide a clean and tunable platform for this challenging problem. The dynamics of spin in nondegenerate ultracold gases is well described by a Boltzmann kinetic equation, which includes free-streaming evolution and exchange-mediated spin rotations \cite{bashkin1981,lhuillier1982}. Using the kinetic equation, it is straightforward to accurately predict the forward dynamics based on initial conditions and preprogrammed dynamical control parameters using computationally inexpensive numerical techniques. However, the inverse problem -- what control parameters, initial and time-dependent, produce a desired target domain-wall trajectory? -- is difficult. It can be extremely computationally expensive for the large parameter spaces needed to provide sufficient control of wall evolution.
 
Machine learning (ML) provides a useful approach to this inverse-design problem. ML has been employed in ultracold gas systems for applications ranging from optimizing experimental procedures \cite{wigley2016,milson2023} to controlling individual atoms in cavities \cite{peters2026}. Ultracold atomic systems have the advantage of offering the ability to easily generate large sets of synthetic data from forward simulations for training ML models \cite{reinschmidt2024}. Applied to domain-wall motion, the trajectories produced by kinetic-equation simulations, paired with the set of parameters that produced them, can be used as training data for supervised learning of neural networks (NN). Neural networks can learn a complicated inverse mapping between domain-wall trajectories and control parameters without explicitly learning the underlying physical equations \cite{lin2026}. Therefore, these models can provide an efficient starting point for optimization, reducing the expensive number of forward simulations required to find suitable controls. The ML model predictions may, in some cases, be sufficiently accurate that no further optimization is required.

\begin{figure*}[ht]
    \includegraphics[width=\linewidth]{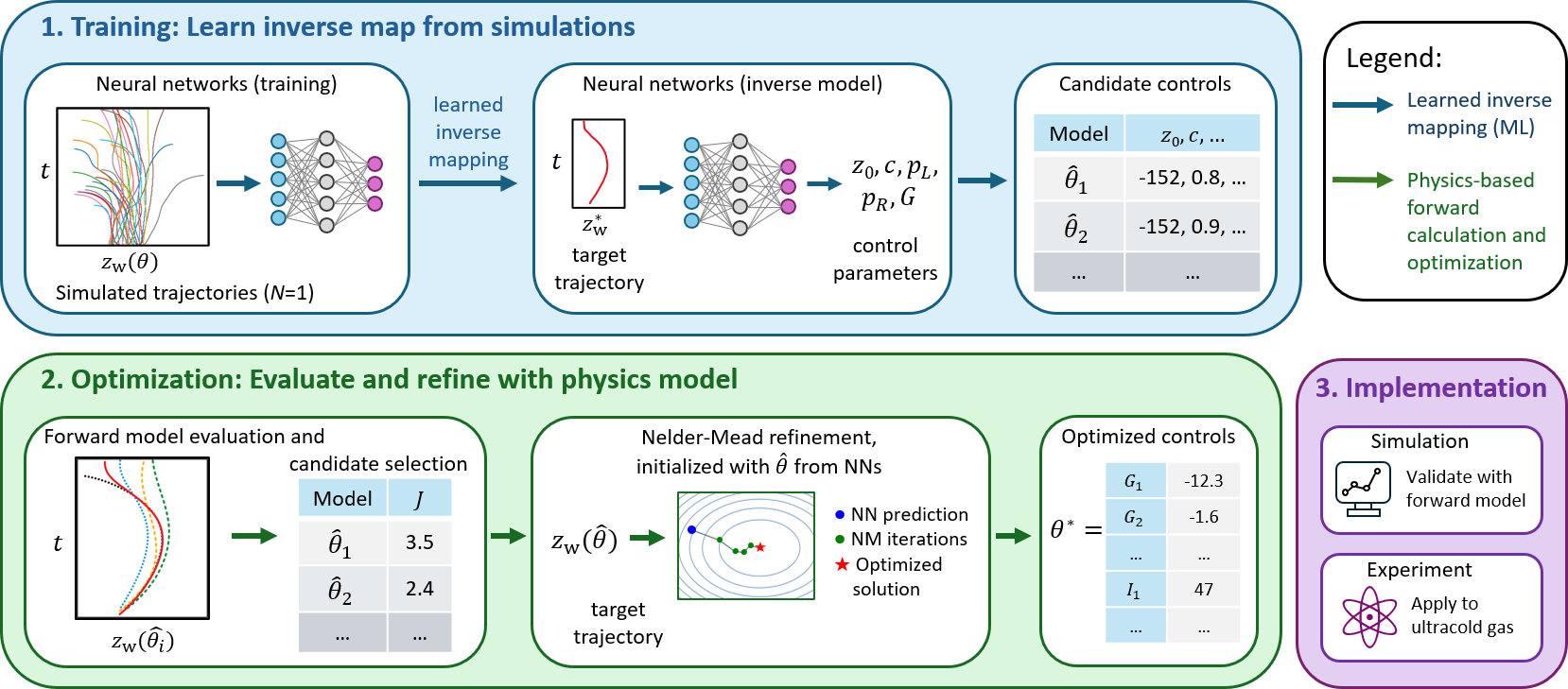}
    \caption{\label{fig:workflow} Workflow used to solve the inverse design control problem of determining control parameters $\theta^*$ that best approximate target domain-wall trajectories $z\sub{w}^*$. (1) Synthetic data from numerical solutions to the kinetic equation $z\sub{w}(\theta)$ with a single effective-field control stage ($N=1$) is used to train four neural networks, which each predict control parameters to produce the target trajectory, along with a weighted average of the NN outputs. (2) The model that produces the best cost function $J$ for the target trajectory forms the starting point $\hat{\theta}$ for a Nelder-Mead optimizer, which iteratively adds effective-field control stages ($N$) until the solution converges. (3) The optimized control parameters $\theta^*$ are evaluated against the target trajectory and experimentally tested.}
\end{figure*}

Previously, we established forward control of domain-wall transport in an ultracold gas \cite{farion2026}; here we address the complementary inverse problem of programming specific domain-wall trajectories. We develop a hybrid ML-assisted approach in which neural networks are trained on simulated trajectories to predict control parameters, with the resulting predictions evaluated using the kinetic-equation forward model and further refined using Nelder-Mead (NM) optimization. A weighted ensemble of four different ML architectures is used to improve the initial predictions, while the optimization introduces an adjustable number of dynamical control stages to further refine the motion (see Fig.~\ref{fig:workflow}). We test the approach at three levels of increasing complexity: i) recovery of control parameters from simulated trajectories, ii) generation of trajectories that approximate specified targets outside the training set, and iii) experimental implementation in the presence of imperfections and parameter drift. Together, these tests demonstrate the use of the hybrid inverse-design approach for programming domain-wall trajectories in a nondegenerate ultracold gas.

\section{Physical system\label{sec:system}}
The domain-wall platform is an ensemble of magnetically trapped ultracold $^{87}$Rb atoms \cite{niroomand2015}. The axisymmetric magnetic potential is highly elongated and is treated as a quasi-one-dimensional system, where radial motion is rapidly averaged and spin dynamics occur in the elongated axial direction. The spin system is a pseudo-spin-$1/2$ doublet formed from two hyperfine ground states: $\ket{1} = \ket{F=1, m_F=-1}$ and $\ket{2} = \ket{F=2, m_F=1}$, where $F$ and $m_F$ are the total angular momentum and magnetic quantum numbers, respectively. The peak density of the atom distribution is $n_0=2\times10^{19}$~m$^{-3}$, and the temperature is $T=650$~nK, well above the Bose-Einstein condensation temperature. Atoms are destructively imaged using absorption imaging.

Spin textures are initialized using a digital micromirror device (DMD) to create spatially patterned off-resonant laser light potentials, which shifts the $\ket{1}-\ket{2}$ transition frequency out of resonance for a two-photon $\pi$~pulse via the ac Stark shift (see \cite{farion2026} for details). Regions where the light intensity transitions from ``on'' to ``off'' form domain walls. The location, width, and transverse phase profile of the domain walls can be adjusted by altering the spatial profile of the optical potential. In this work, we restrict ourselves to a single domain wall, placed off-center in the magnetic trap.

The evolution of magnetization is described by a semi-classical kinetic equation, where the system is characterized by a magnetization density $\vec{m}(z,p,t)$, with axial position $z$ and momentum $p$. The components of $\vec{m}$ are expressed on the Bloch sphere using axes $(\hat{u}_\parallel,\hat{u}_\perp,\hat{u}_\perp^*)$. The magnetization dynamics obey the kinetic equation
\begin{equation}
  \partial_t \vec{m} +  \frac{p}{m\sub{Rb}} \partial_z \vec{m} - m\sub{Rb} \omega_z^2 z \partial_p \vec{m} - \vec{\Omega} \times \vec{m} = \partial_t \vec{m} |\sub{coll} \label{eqn:kinetic},
\end{equation}
where $m\sub{Rb}$ is the atomic mass, $\omega_z$ is the axial trap frequency, and $\partial_t \vec{m} |\sub{coll}$ represents radially averaged collisional relaxation \cite{nikuni2002}. The $\vec{\Omega}\times\vec{m}$ term is a spin torque arising from spin-exchange collisions that manifest as a precession around the local effective field $\vec{\Omega}$. The effective field,
\begin{equation}
   \vec{\Omega}(z,t) = \frac{g}{\hbar}\vec{M}(z,t) + \Delta(z,t)\hat{u}_\parallel, \label{eqn:potential}
\end{equation}
contains the spatial magnetization distribution $\vec{M}(z,t) = \int dp\, \vec{m}(z,p,t)/2\pi\hbar$ and an effective magnetic field $\Delta$, with $g$ representing the mean-field interaction strength.

$\vec{M}$ is the observable magnetization distribution. Its longitudinal component is $M_\parallel(z,t) = n_2(z,t) - n_1(z,t)$, with $n_1$ and $n_2$ the number densities of the two spin states. The transverse magnetization $M_\perp e^{i\phi}$ is a measure of the coherence between the two internal states, and $\phi$ is the relative transverse phase. 

The effective magnetic field $\Delta(z,t)$ is created with spatially patterned off-resonant optical fields using the DMD and is a key spatiotemporal control parameter for domain-wall evolution. Note that the direct force on spins from the inhomogeneous optical potential is negligible, and the effective field's primary effect is via locally modifying Larmor precession frequencies, which can augment or inhibit the magnetization dynamics through ensuing spin-exchange collisions.

\section{Forward calculation of domain-wall motion\label{sec:forward}}
To solve the forward problem -- given a set of control parameters $\theta$, what is the ensuing domain-wall trajectory $z\sub{w}(\theta,t)$?~-- Eq.~(\ref{eqn:kinetic}) is integrated using a finite-difference, alternating-direction implicit Crank-Nicolson scheme, and the resulting domain-wall positions are found using an algorithm based on the zero-crossings of $M_\parallel$. The key observable we focus on then is the domain wall trajectory $z\sub{w}(\theta,t)$.
%, where $\theta$ is the set of physical parameters used to control domain-wall motion. 
The time-dependence of $z\sub{w}(\theta)$ is suppressed for clarity. The forward model serves two roles in the present work: generating synthetic training data and evaluating and refining the ML-predicted controls. 

\begin{figure}[t]
    \includegraphics{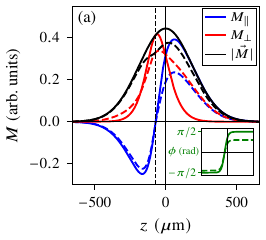}
    \hfill
    \includegraphics{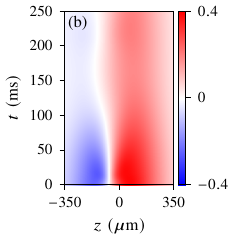}
    \par
    \includegraphics{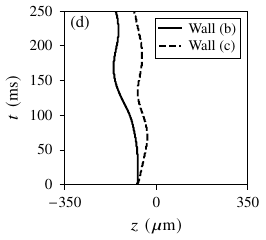}
    \hfill
    \includegraphics{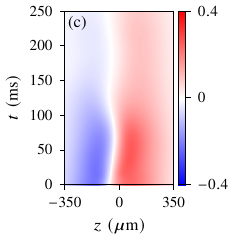}
    \caption{ \label{fig:forward} Examples of simulated dynamics using two sets of control parameters. (a) Initial magnetization profiles of two cases with different $(c,p_L,p_R)$ values. The solid lines are for $(1,1,1)$ (Case 1) and dashed lines have $(0.8,0.9,0.6)$ (Case 2). The vertical dashed line indicates the initial wall position $z_0$. (b)--(c) Evolution of $M_\parallel$ for Case 1 and 2. Initially $G=-20$~Hz/mm and changes to +10~Hz/mm at $t=200$~ms for both cases. All other parameters are common between cases. (d) Domain-wall trajectories $z\sub{w}(\theta,t)$ for both cases extracted by finding nodes in $M_\parallel$.} % paper_simulation_basics.ipynb
\end{figure}

Out of the substantial parameter space of controls for domain-wall dynamics, we choose two groups of parameters that previous experimental studies identified as particularly important for trajectory control \cite{niroomand2015,farion2026}. The first group controls the initial spin texture: domain-wall position, $z_0$, which influences diffusion via the ensemble-wide spin balance; transverse coherence, $c$, which strongly influences the domain-wall lifetime and sets an upper limit on exchange-driven spin currents; and the relative orientations of the two domains, $p_L$ and $p_R$ for left and right domains respectively, which affect exchange-driven currents by modifying the spin texture across the domain wall. The initial longitudinal magnetization is modeled with a thermal momentum distribution and a phenomenological spatial distribution given by 
\begin{equation}
   M_\parallel(z,0) = P(z)\, n(z) \tanh \left(\frac{z - z_0}{\lambda_0} \right),  \label{eqn:initial_Sw}
\end{equation}
where $\lambda_0=80~\mu$m is the initial wall width, and the atom number density is $n(z) = n_0 \exp(-z^2/2\sigma_z^2)$ for cloud width $\sigma_z$. The domain polarization modifier is
\begin{equation}
   P(z) = \begin{cases}
      p_L, & z < z_0, \\
      p_R, & z \ge z_0,
   \end{cases}    \label{eqn:polarization_modifier}
\end{equation}
which represents a rotation of each domain [see Fig.~\ref{fig:forward}(a)].

The transverse spin is parameterized as $M_\perp(z,0) = c \left[ n(z)^2 - M_\parallel(z,0)^2 \right]^{1/2}$. At $c=1$ the initial magnetization is fully coherent with magnitude $|\vec{M}| = n(z)$, while $c<1$ decreases the transverse spin (coherence). The transverse phase winds across the wall according to $\phi(z) = P(z) \frac{\pi}{2} \tanh \left[ (z - z_0)/\lambda_0 \right] $. When $p_L = p_R = 1$, the transverse magnetization rotates by $\pi$ from one domain to the other, whereas $p_{L/R} < 1$ produces a rotation of less than $\pi$.

In addition to the initial spin texture parameters $(z_0, c, p_L, p_R)$, dynamics are controlled through the effective magnetic field $\Delta(z,t)$, whose spatial variation produces position-dependent transverse spin rotation. Field-driven modifications to the spin texture modify exchange-driven spin currents through the domain wall, thereby altering the wall's evolution \cite{graham2018}. To simplify the vast spatiotemporal parameter space for $\Delta(z,t)$, we limit $\Delta$ to linear effective-field gradients that are dynamically changed in a small number of stages during domain-wall evolution. The evolution time is partitioned into $N$ sequential stages of length $I_k$ and
\begin{equation}
   \Delta(z,t) = 2\pi  G_k  z \label{eqn:piecewise_potential}
\end{equation}
for $t$ in the $k^{\mathrm{th}}$ interval of the $k = 1\ldots N$ stages. $\theta = (z_0,c,p_L,p_R,G_k,I_k)$ forms the set of control parameters outputted by the ML-assisted optimization pipeline. Figure~\ref{fig:forward} shows examples of two different initial spin textures, their evolution, and their trajectories $z\sub{w}(\theta)$. 

\section{Machine-learning inverse model\label{sec:ML}}

To obtain specific domain-wall trajectories for controllable dynamics studies or atomtronic applications, one must know \emph{a priori} which control parameters will give the desired motion. This inverse design control problem -- which control parameters produce the desired domain-wall dynamics? -- is extremely challenging for standard optimization techniques, because the parameter space of control and motion is large, with many local minima. This difficulty motivates an inverse-modeling approach based on machine learning.

For a prescribed target trajectory $z\sub{w}^*$, the inverse-control problem is to determine the control parameters $\hat{\theta} = (\hat{z_0}, \hat{c}, \hat{p_L}, \hat{p_R}, \hat{G_k}, \hat{I_k})$ that produce dynamics in which the resulting $z\sub{w}(\hat{\theta})\simeq z\sub{w}^*$. The target trajectory $z\sub{w}^*$ is an independently specified path in the sense that there are no particular conditions for the wall position, velocity, or acceleration. Indeed, $z\sub{w}^*$ may not even be a physically realizable trajectory, either through the limited set of control parameters or allowed by the kinetic equation at all. The challenge for the ML model is to predict a physically realizable trajectory as close as possible to the target trajectory, regardless of the feasibility of the exact $z\sub{w}^*$. It is not known if a given solution is unique, but the goal is to find a control parameter set that well approximates the desired trajectory. Additionally, it should be emphasized that the training set of $\{\theta,z\sub{w}(\theta)\}$ is all the input information the model is given, which means most of the phase-space information contained in $\vec{m}(z,p,t)$, as well as the kinetic equation itself, is not available to the model.

To solve the inverse-control problem and find $\hat{\theta}$, we train neural networks on a synthetic data set using supervised learning. Since, for a given trajectory $z\sub{w}^*$ it is not clear in advance which NN architecture is the optimal starting point for the subsequent optimization stage, we train four different NNs: a dense NN (DNN), a one-dimensional convolutional NN (CNN), a recurrent NN (RNN), and an encoder-only transformer. The input to each is simulated wall trajectories, pre-processed according to the model type. The DNN flattens $z\sub{w}^*$ into a vector. The CNN processes the trajectory as a single-channel sequence, sliding shared kernels along the time axis to detect features. The RNN is a stack of gated recurrent units (GRUs) \cite{GRU_original} that reads the input point by point and encodes it in a final hidden state. The transformer uses a multi-head self-attention mechanism to relate distant points of the trajectory to one another in a single step. The model architectures are described in App.~\ref{app:architectures}.

Training data is generated by sampling $\theta$ uniformly over physically motivated ranges and solving Eq.~\ref{eqn:kinetic} for the resulting trajectory $z\sub{w}(\theta)$. To keep the data set size reasonable, only a single-stage effective field gradient $G$ is used, and direct optimization is used to extend the number of potential stages (see Sec.~\ref{sec:refinement}). The parameter ranges are guided by physical limits (e.g.~polarization $\leq1$), symmetries (e.g.~left-right trap symmetry), or empirical observations of parameters that drive unwanted behavior (e.g.~large effective field gradients drive rapid decoherence).

\begin{figure}
    \includegraphics{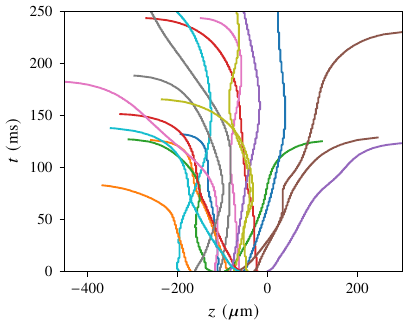}
    \caption{\label{fig:walls_samples} Sample trajectories $z\sub{w}(\theta)$ from the training set. Each trajectory is extracted from a forward solution of Eq.~\ref{eqn:kinetic} with a random draw of control parameters $\theta$. Different trajectory lifetimes $\tau$ occur as walls are either ejected from the cloud or cloud-wide domain oscillations occur.}
\end{figure}

The data set contains 5000 simulated trajectories, split into 4000 training, 500 validation, and 500 test samples. The validation and test sets provide an evaluation of the model's ability to recover the generating parameters before being applied to arbitrary trajectories. Examples generated from different $\theta$ are shown in Fig.~\ref{fig:walls_samples}. Training minimizes the mean-squared error (MSE) of the four predicted control parameter values as a convenient loss function for supervised learning, and we employ a more physically-motivated metric for the subsequent optimization (see Sec.~\ref{sec:refinement}). Though another metric is ultimately used for model evaluation, the MSE still gives insight into the model performance.

The NNs predict $(c,p_L,p_R,G)$. Initial wall position $z_0$ strongly affects the dynamics \cite{farion2026}, and it is inferred directly from the target trajectory and not included in the inverse mapping. The NM optimization refines the predicted parameters and can expand the gradient and interval controls to multiple stages (see Sec.~\ref{sec:refinement}).

Since the NNs process trajectories in fundamentally different ways, we also combine their individual predictions into an ensemble formed from a per-parameter combination of the four individual NN outputs. See App.~\ref{app:architectures} for details. The fitted weights for the ensemble combination are given in Table~\ref{tab:ensemble_weights}. Among the individual models, the RNN and transformer perform better on the test set, suggesting that capturing longer-range temporal relationships is important. The ensemble gives the lowest MSE among the models considered.

\begin{table}
   \begin{tabular}{lcccc}
   \hline
   Label & DNN & CNN & RNN & Transformer \\
   \hline
   $c$   & 0.000 \quad & 0.000 \quad & 0.730 & 0.270 \\
   $p_L$ & 0.000 & 0.000 & 0.500 & 0.500 \\
   $p_R$ & 0.000 & 0.000 & 0.498 & 0.502 \\
   $G$   & 0.000 & 0.002 & 0.563 & 0.435 \\
   \hline
   \end{tabular}
   \caption{\label{tab:ensemble_weights} Fitted ensemble weights for each normalized target parameter, obtained by minimizing the validation MSE of Eq.~\ref{eqn:ensemble_mse}. Weights are nonnegative and each row sums to one. The DNN and CNN receive essentially zero weight, and the ensemble is chiefly a combination of the RNN and transformer, the two most accurate single models.}
\end{table}

Figure~\ref{fig:NM} shows examples of $z\sub{w}^*$ and $z\sub{w}(\hat{\theta})$. In Fig.~\ref{fig:NM}(a) the model prediction is already extremely accurate. However, in Fig.~\ref{fig:NM}(b)--(d) the model prediction alone is insufficient, and further optimization is required.

\section{ML-assisted optimization\label{sec:refinement}}

\looseness=-1 When the model prediction is unsatisfactory, further refinement is required. Directly applying traditional optimization techniques fails for large, complicated control-parameter landscapes such as that used here, and random initializations for optimization fail to produce satisfactory solutions. A single forward calculation is computationally inexpensive, but the many forward-model evaluations required for direct inverse optimization can be extremely expensive. However, using the ML model output $\hat{\theta}$ as a starting point for further optimization allows convergent refinement to an improved set of control parameters $\theta^*$ in a computationally inexpensive way. We apply the derivative-free Nelder--Mead (NM) simplex method \cite{NM_original,NM_adaptive}, using a wall-distance metric $J$ as the cost function. The cost function is not a smooth function of the control parameters, so a derivative-free method like Nelder-Mead is appropriate; however, because NM is a local optimization algorithm that can be sensitive to initialization, the NN prediction provides a vital starting point.

The cost function is a metric that quantifies both spatial and temporal mismatch between a simulated and target trajectories:
\begin{equation}
  \begin{split}
    J[z\sub{w},z\sub{w}^*] \equiv \frac{1}{dz} \left(\vphantom{\sum_i^L}\right. &\frac{1}{\ell\sub{min}} \sum_{i=1}^{\ell_{\min}} \left| z\sub{w}(t_i) - z\sub{w}^*(t_i) \right| + \\
    & \left.\vphantom{\sum_i^L} (\ell^* - \ell) H[\tau^* - \tau] \Delta z \right),  %\left/right. prints no symbol & vphantom gets the size right across the line break
  \end{split}
   \label{eqn:unweighted_cost}
\end{equation}
where $\tau$ $(\tau^*)$ and $\ell$ $(\ell^*)$ are simulated (target) wall lifetime and simulation time steps within that lifetime, $\ell\sub{min}=\min(\ell,\ell^*)$, and $dz$ is the spatial grid spacing. The Heaviside function $H[\tau^*-\tau]$ imposes a penalty if a simulated wall dies earlier than the target but contributes nothing if the simulated wall outlives the target, driving the optimization procedure toward walls that live at least as long as the target. The factor $\ell^*-\ell$ increases the penalty with the lifetime difference, and the spatial range of the simulation, $\Delta z$, serves as a scale factor here. 

The cost function is empirically motivated. Depending on the application, a wall that never strays far from $z\sub{w}^*$ but never overlaps may be preferable to a wall that overlaps $z\sub{w}^*$ until large deviations at the trajectory end, or vice versa. Similarly, a wall solution that lives at least as long as $z\sub{w}^*$, but with some deviations, may be preferable to one that overlaps completely but dies too soon. The form of $J$ used here balances spatial overlap with lifetimes. Absolute error is used instead of squared error to avoid giving undue weight to possible large deviations occurring only for a small number of steps near the end of trajectories, when small control parameter imperfections lead to larger mismatch. The algorithms and results remain robust to modified cost functions, though they result in different optimized trajectories $z\sub{w}(\theta^*)$ based on the preferences expressed by a specific $J$.

Note that the NNs are trained to minimize MSE, not $J$, since using $J$ would require a forward calculation in every step of NN training. The NN model that produces the lowest MSE does not always produce the smallest $J$. Therefore, we use the forward-model to select the $\hat{\theta}$ that produces the smallest $J$ for a given target trajectory from the candidate predictions. Optimization begins using $\hat{\theta}$ as a starting point. To optimize for more complicated target trajectories, adding stages to the effective magnetic field (Eq.~\ref{eqn:piecewise_potential}) is required. However, multiple stages would increase the data set size required for NN training to infeasible sizes, but using a hybrid approach of single-stage NN training and multi-stage NM optimization makes the problem tractable.

The results are refined with increasing potential stages, starting at $N=1$ and adding subsequent stages to expand the trajectory space accessible under the chosen control parameters, at the cost of additional control complexity. In addition to the initialization parameters, the NM optimization optimizes the set of effective-field gradients and intervals over which they are applied $(G_k, I_k)$ [see App.~\ref{app:optimization} for details]. Domain-wall motion is driven by spin currents generated through a combination of diffusion and coherent exchange-mediated spin currents as atoms move across the domain wall. Spatially varying effective field gradients modify the transverse spin texture via spatially-dependent spin precession. The altered spin texture in turn modifies exchange-driven spin currents across the domain wall, leading to domain-wall motion that can accelerate, slow, or even reverse. The optimization approach is particularly effective because deviations between model and target trajectories typically are most pronounced at later evolution times, which can be corrected by increasing $N$ for finer control during evolution.

\section{Inverse design of domain-wall trajectories\label{sec:results}}

We demonstrate the efficacy of the ML-assisted optimizer by benchmarking it against a number of independently specified target trajectories using the wall-distance metric $J$. The target trajectories are hand-drawn. They are not produced by the kinetic equation, and it is not known if they are achievable with the limited control parameter space the optimizer has access to or if they are even physically permitted by the kinetic equation at all. Regardless, the task of the optimizer is to find optimized control parameters $\theta^*$ that produce a physically realizable trajectory $z\sub{w}(\theta^*)$ that is as close as possible to target trajectory $z\sub{w}^*$, as determined by $J$.

\begin{figure*}[t]
  \begin{minipage}[c]{0.7\textwidth}
    \includegraphics{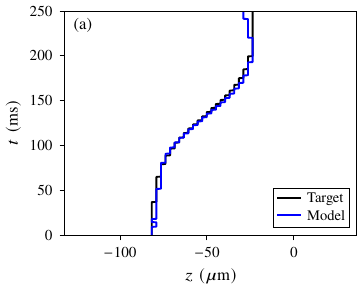}\hfill
    \includegraphics{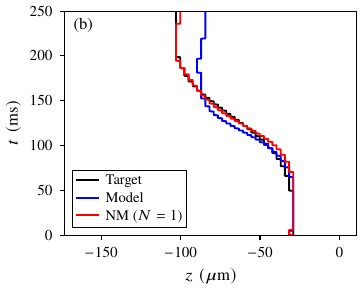}
%    \vspace{0cm} % Space between top and bottom rows
    \includegraphics{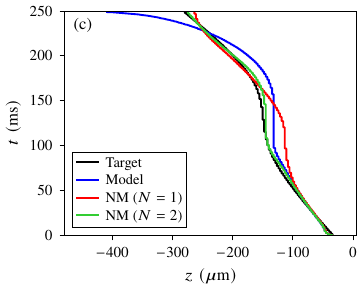}\hfill
    \includegraphics{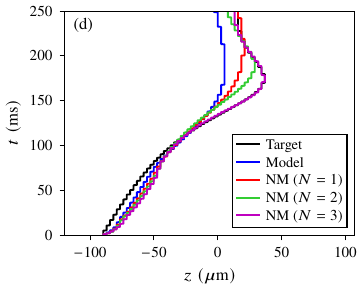}
  \end{minipage}
  \hfill
  \begin{minipage}[c]{0.28\textwidth}
    \textbf{(e)}
    \vspace{0.2cm}
    \begin{ruledtabular}
      \begin{tabular}{ccc}
       Target & Prediction & $J$ \\
        \hline
        (a) & ML model & 0.5 \\
        \hline
        (b) & ML model & 2.5 \\
         & NM ($N=1$) & 0.6 \\
        \hline
        (c) & ML model & 6 \\
         & NM ($N=1$) & 4.7 \\
         & NM ($N=2$) & 1.4 \\
        \hline
        (d) & ML model & 4.7 \\
         & NM ($N=1$) & 3.1 \\
         & NM ($N=2$) & 2.7 \\
         & NM ($N=3$) & 1.6 \\
      \end{tabular}
    \end{ruledtabular}
  \end{minipage}
  \caption{\label{fig:NM} Examples of the ML-assisted optimization scheme applied to hand-drawn target trajectories. In each panel the target is shown in black, and the ML model output before refinement is shown in blue. (a) A case where the model prediction $\hat{\theta}$ already follows the target closely; no further refinement is needed. (b) Single-stage refinement, where the NN model prediction is used as the starting point of the Nelder--Mead (NM) optimization, which adjusts $\theta^*$ to bring the simulated wall close to the target. (c) A target wall requiring multiple refinement stages ($N=2$) for convergence. (d) A more complex target requiring $N=3$ stages to capture the curvature near 170~ms, shown together with the NN prediction and NM results for $N=1$ and $N=2$ cases. (e) Cost function $J$ values for the solutions shown in (a)-(d). The absolute value of $J$ depends on the spatial and temporal discretization and is primarily used here to compare solutions for the same target.}
  % file: paper_after_training_model_v5.ipynb
\end{figure*}

Figure~\ref{fig:NM} demonstrates the inverse-control procedure on several hand-drawn $z\sub{w}^*$, none of which are taken from the test set. The examples illustrate cases where increasing refinement is required, starting with Fig.~\ref{fig:NM}(a) where the model prediction alone is sufficient without requiring any optimization. However, certain trajectories require finer control to produce sufficiently small $J$ values, such as in Fig.~\ref{fig:NM}(b), where NM optimization is employed to achieve a superior solution. Starting from the model prediction, the NM algorithm adjusts the components of $\hat{\theta}$ through its geometric operations, and the simulated trajectory $z\sub{w}(\theta^*)$ converges to the target as the cost $J$ decreases. Though the trajectories in Fig.~\ref{fig:NM}(a) and (b) appear similar, nearly mirror images of each other, the underlying magnetization dynamics differs. In (b), the domain-wall's motion is halted further toward the edge of atomic cloud, which requires more precise control since spin-exchange interactions decrease with decreasing density at the cloud's edge. The exact effective field gradient and domain polarization must be refined to adequately enhance spin rotation to achieve the desired behavior.

More complicated trajectories involve additional changes in sign of the domain-wall velocity or acceleration. Generally, these trajectories require adding stages of effective magnetic field gradients $(G_k, I_k)$ during the wall evolution, and each change in the effective field drives different spin currents across the domain wall, thus altering the wall's motion. As described in Sec.~\ref{sec:refinement}, stages are added progressively until the refined trajectory converges to the target. Figure~\ref{fig:NM}(c) shows a hand-drawn target trajectory where the NN model fails to capture key qualitative features, namely the final bend at the end of the trajectory. NM refinement with a single stage ($N=1$) recaptures the qualitative behavior but still lacks a sufficiently small $J$. A second stage of NM optimization ($N=2$) significantly improves $J$. The optimized gradients are $(G_1,G_2)=(0.2,-5.3)$~Hz/mm, which are both small but needed to capture the subtle details of the target.

Lastly, Fig.~\ref{fig:NM}(d) shows a more complex example in which neither $N=1$ nor $N=2$ can reproduce the strong curvature in the target wall motion near $170$~ms. This feature can be duplicated with $N=3$, but at the cost of pulling the early part of the simulated trajectory slightly to the right of the target. This example shows that for a given $N$, sometimes the algorithm must compromise and produce a wall that deviates in one part of the trajectory to get closer to another part of the target. Where that deviation occurs is influenced by the particular form of $J$, here chosen with a balance between spatial and temporal differences and linear weighting of wall distances. 

The optimizer can expose a mismatch between desired trajectory and the currently available control basis, but it cannot by itself identify whether the limitation is fundamental physics or insufficient control parametrization. The solutions to the latter issue can become computationally costly or experimentally infeasible in the case of adding large numbers of potential stages, and thus we restrict ourselves to a small number of empirically identified impactful control parameters.

\section{Experimental implementation}

\begin{figure*}[htbp]
  \includegraphics[width=0.33\linewidth]{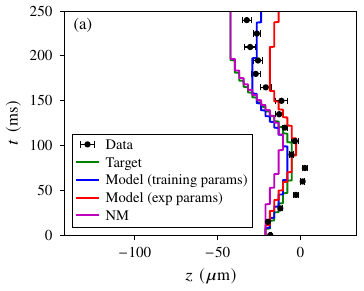}\hfill
  \includegraphics[width=0.33\linewidth]{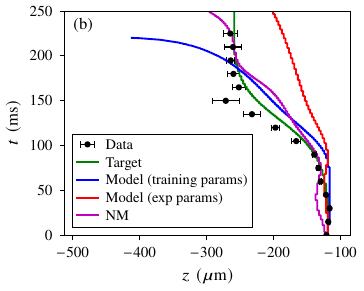}\hfill
  \includegraphics[width=0.33\linewidth]{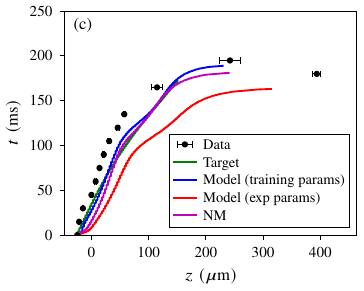}
  \caption{\label{fig:expmt} Example experimental implementations of ML-assisted inverse design control. Target trajectories (green) are modeled by the NNs (blue). The forward simulations are updated to account for drift in fixed experimental parameters (red), and NM optimization is performed with the new parameters (purple). Experimental data (black) shows reasonable agreement with the ML-assisted model predictions. Uncertainties are given by the half-widths of the domain-wall regions identified by a threshold algorithm \cite{farion2026}.}
\end{figure*}

We realize the optimized domain-wall trajectories on the experimental platform described in Sec.~\ref{sec:system}. Three examples of experimentally engineered domain-wall motion are shown in Fig.~\ref{fig:expmt}. Target trajectories are drawn and fed into the ML-assisted optimization algorithm. The optimized solution, $\theta^*$, for each specific target trajectory is applied to domain-wall creation and evolution. Specifically, when patterning the optical potential with the DMD, we place the on-off transition of the light intensity at $z_0$, and alter the light intensities of ``on'' and ``off'' regions to produce the required spin polarizations $(p_L, p_R)$. Though the coherence $c$ may be altered through small adjustments to the optical potential, e.g.~with the addition of spatial inhomogeneity to the light, we restrict the experimental demonstrations to trajectories requiring high coherence for experimental ease, increasing domain lifetimes and improving domain-wall signal-to-noise ratios. The transverse phase profile is not adjusted at this time, though it may be patterned after wall creation with spatially inhomogeneous off-resonant light to adjust transverse spin orientations. The training set for the NNs assumes a physically-motivated form of $\phi(z)$ based on a single measured transverse-spin profile. Additionally, we implement only one potential stage and use a single effective-field gradient $G$, although this is a straightforward addition for future control.

The experimental implementation is complicated by the coupling between adjustable control parameters and the fixed modeling conditions. In particular, changing $\theta$ can also change the initial transverse magnetization profile, which changes dynamics, so the initial conditions used to generate the NN training set and perform the original NM optimization do not match those of the experimental realization. While the initial conditions can be remeasured and the training set regenerated, this is not always necessary: provided the changes are sufficiently small, the physics-based NM optimization can account for the resulting drift without retraining the NNs.

In Fig.~\ref{fig:expmt}, we retain the original NN prediction $\hat{\theta}$ but update the fixed parameters in the forward model to their experimentally measured values before performing NM optimization. We do not iterate this prediction-and-remeasurement procedure further, and residual disagreement with experiment likely reflects the remaining coupling between adjustable controls and initial conditions. This limitation arises from the present experimental implementation rather than from the inverse-design method itself. Discrepancies may also arise from imperfections in the effective field potentials ($G_k$) or unmodeled effects such as atom loss from 2- and 3-body collisions. Finally, due to current experimental constraints, we choose target trajectories for which a single control stage ($N=1$) provides a satisfactory approximation.

\section{Discussion}

The NN prediction is a critical component to the optimization process. When initialized with random seeds instead of the NN predictions, the NM algorithm generally fails to converge to the target wall in $\sim$500 forward iterations ($\sim$1~hour), compared with $\sim$25 forward iterations ($\sim$4~minutes) for convergence with the NN initialization ($N=1$). Additionally, the hybrid approach is useful because the NNs do not need to be retrained every time the experimental apparatus drifts, since the forward model and optimization can absorb some parameter drift, as demonstrated by the experimental realization.

\begin{figure*}[htbp]
  \includegraphics[width=0.33\linewidth]{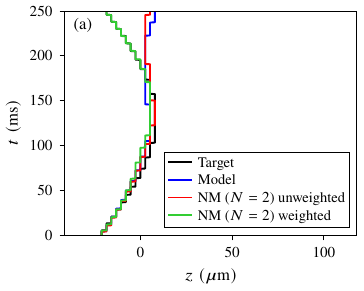}
  \includegraphics[width=0.33\linewidth]{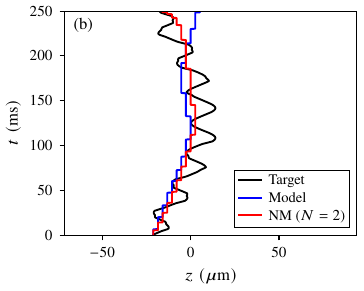}\hfill
  \includegraphics[width=0.33\linewidth]{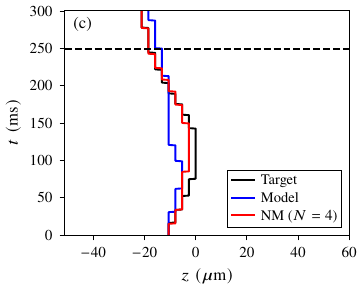}
  \caption{\label{fig:discussion} Sample trajectory optimizations illustrating the adaptability of the hybrid ML-assisted optimization scheme. a) An example where a weighted cost function improves the NM refinement. The model prediction ($J=1.7$) and the unweighted $N=2$ refinement ($J=1.4$) both fail to follow the target trajectory at longer times. Using the unweighted optimization to seed the weighted refinement (Eq.~\ref{eqn:NM_weighted_cost}) concentrates the optimization effort on poorly matched regions and improves the solution (unweighted $J=0.6$). b) ML-assisted optimization for a target with exaggerated oscillations not realized by the forward model. Neither the NN model prediction ($J=2.9$) nor the NM refinement ($J=2.0$) reproduces these oscillations, but the final result follows the overall trend of the target. c) Example where the physics-based forward calculation is used to extend the prediction past the extent of the NN training set data. The dotted line shows the extent of the trajectories used to train the NNs. The model prediction based on the truncated target trajectory is used in the NM optimization of the full target trajectory.}
\end{figure*}

One limitation to the hybrid model is that occasionally $\hat{\theta}$ lies in a region that traps the NM search locally, and the optimization moves little from $\hat{\theta}$. Such cases can be addressed by modifying the cost function to include weights, assigning larger weights to the parts of the trajectory where the simulated and target walls differ most. The weighted cost function is a generalized version of Eq.~\ref{eqn:unweighted_cost},
\begin{equation}
  \begin{split}
    J\sub{w} = \frac{1}{dz} \left( \vphantom{\sum_k^\ell} \right. & \frac{\sum_{k=1}^{\ell_{\min}} w_k \left| z\sub{w}(t_k) - z\sub{w}^*(t_k) \right|}{\sum_{k=1}^{\ell_{\min}} w_k} + \\
     & (\ell^* - \ell) H[\tau^* - \tau] \Delta z \left. \vphantom{\sum_k^\ell} \right).   \label{eqn:NM_weighted_cost}
  \end{split}
\end{equation}
The weight $w_k$ for the $k^{\mathrm{th}}$ time step is kept fixed during an individual NM minimization and is derived from the residuals of the preceding optimization according to $w_k = 1+\frac{1}{dz}\left| z\sub{w}(\hat{\theta}_{i-1}, t_k) - z\sub{w}^*(t_k) \right|$, for the $i^{\mathrm{th}}$ optimization iteration. The added weights reshape the cost landscape so the search is no longer trapped in a local minimum where the unweighted run stalled. Figure~\ref{fig:discussion}(a) shows an example of this scheme.

The ML-assisted optimization pipeline returns a trajectory generated by the forward model even when the target lies outside the accessible trajectory space. The NM method then refines it into a wall that is an approximation of the target, though without necessarily capturing all of its geometric features. Figure~\ref{fig:discussion}(b) shows such a case, where the target wall is a path with exaggerated oscillations that the model does not reproduce, yet the simulated wall tracks its overall trend. This behavior could be particularly helpful when the target is noisy, as with an experimental trajectory, or when a hand-drawn target is far from any path the forward model can produce. However, the model is not able to discriminate between walls that are physically permitted by the kinetic equation but not realizable with the limited set of control parameters, and those that lie outside of the trajectory space allowed by the kinetic equation at all. 

The versatility of the ML-assisted optimization is further demonstrated by extending the optimization beyond the time window used for NN training. In Fig.~\ref{fig:discussion}(c), the target trajectory extends to 300~ms, while the NN training data was limited to 250~ms. Because the NM optimization is initialized with the NN prediction and then extended with forward calculations of the kinetic equation, it is not restricted to the time window used for NN training. By adding an extra control stage ($N=4$), the NM refinement accurately reproduces the target trajectory beyond the training set limit.

% \begin{figure}
%     \includegraphics{Oscillating_target}
%     \caption{ML-assisted optimization for a target with exaggerated oscillations that the forward model does not realize. Neither the NN model prediction ($J=2.9$) nor the NM refinement ($J=2.0$) reproduces these oscillations, but the final result follows the overall trend of the target.}
%     \label{fig:stability}
%     % file: paper_after_training_model_v5.ipynb    
% \end{figure}

\section{Conclusion}

We have implemented an ML-assisted optimization pipeline for solving the inverse problem of determining control parameters  necessary to generate desired domain-wall dynamics. Using only a limited amount of information -- the position of the domain wall itself, and nothing more about the full magnetization phase space -- we train NNs to approximate the inverse control mapping. While the NN outputs are reasonably accurate already, we obtain further refinement with a physics-based optimizer stage that leverages the NN output to substantially reduce the computational cost of inverse optimization. The resulting hybrid approach enables trajectory-level programming of domain-wall motion in an ultracold gas, including targets that may not be not exactly realizable within the available control space. For such targets, the method produces a physically realizable trajectory that provides a useful approximation to the specified target.

The control parameter space represented by the NN model can be expanded to include more initial conditions and, more usefully, a wider range of effective magnetic-field profiles. Currently, we employ a small number of linear effective-field gradients that are changed during the domain-wall evolution. However, it is experimentally straightforward to generate more general spatial light patterns, which could provide additional control over the domain-wall dynamics. Increased spatial control may allow fewer temporal stages, although at the expense of a larger spatial parameter space. An interesting question for future work is whether transfer learning can be used to extend the existing models to these expanded control spaces while reducing the amount of additional training data required. More generally, the combination of learned inverse mappings with physics-based optimization provides a route toward increasingly flexible control of domain-wall trajectories and magnetization dynamics in ultracold gases.

\begin{acknowledgments}
The authors thank C. Banning and A. Choinski for technical assistance with the experimental realization. This research was supported by NSERC. 

\emph{Data availability.}
The data and code that support the findings of this study are available from the corresponding author upon reasonable request.
\end{acknowledgments}

\appendix
\section{Model architectures and training\label{app:architectures}}

All neural networks map a wall trajectory to normalized target parameters $\theta=(z_0,c,p_L,p_R,G)$, save that $z_0$ is set directly from the first point of $z\sub{w}^*$ and is not inferred. Trajectory positions are normalized to $[0,1]$ for the DNN and CNN and to $[-1,1]$ for the RNN and transformer. Training parameter ranges are given in Table~\ref{tab:params}.

\begin{table}
   \begin{tabular}{lll}
   \hline
   Label & \quad NN & NM \\
   \hline
   $z_0$   & [-200, 0]~$\mu$m & Fixed \\
   $c$   & [0.5, 1] & [0, 1] \\
   $p_L$ & [0.1, 1] & [0, 1] \\
   $p_R$ & [0.1, 1] & [0, 1] \\
   $G$   & [-50, 10]~Hz/mm \quad\quad & [-80, 80]~Hz/mm \\
   \hline
   \end{tabular}
   \caption{\label{tab:params} Parameter ranges used for NN training and NM optimization. Smaller ranges are used for training to limit the required data set size, and larger ranges are employed in NM refinement.}
\end{table}

Because trajectories have different lifetimes, they are post-padded to the common length of the simulation grid size and downsampled with a model-dependent stride $t\sub{step}$ (Table~\ref{tab:training_hyperparams}). The DNN and CNN use zero padding without masking. The RNN and transformer pad with $2$ and construct a boolean mask based on that value, which prevents padded time steps from updating the recurrent state in the RNN and excludes them from both attention and final max pooling in the transformer. All biases are initialized to zero.

Each model uses a four-unit sigmoid output layer with Glorot uniform initialization \cite{Glorot_initializer}. Training minimizes parameter MSE using the optimizer AdamW \cite{AdamW}. The learning rate is initially constant and then multiplied by a decay factor at each subsequent epoch. Early stopping acts as a regularization and restores the weights with the lowest validation loss when training stops. Other settings are listed in Table~\ref{tab:training_hyperparams}. All models were implemented in the Keras deep learning framework \cite{keras}. Further details about each network are given below. 

\textbf{DNN:} With $t\sub{step} = 30$, the padded, downsampled trajectory is a vector of length 28. The network is a stack of three hidden dense layers of 128 units each with rectified linear unit (ReLU) activation, followed by the output layer. Hidden weights use He normal initialization \cite{He_initializer}.

\textbf{CNN:} With $t\sub{step} = 15$, the input of length 56 is treated as a single-channel sequence -- a grayscale image of a single row of pixels, where the pixel intensity at each time index is the normalized wall position. Local trajectory features are extracted by two convolutional blocks (each using kernel size 5, stride 1, `valid' padding, and ReLU activation): the first block (two 64-filter layers) and the second block (two 128-filter layers), both with stride and max pooling of size 2. The feature maps are then flattened and passed through one hidden dense layer (32 units) before the output layer. Convolutional and hidden dense weights use He normal initialization.

\textbf{RNN:} With $t\sub{step} = 5$, the input length is 167. A masking layer flags the padded entries, which pass through four gated recurrent unit (GRU) layers \cite{GRU_original}, with hidden dimension 256, tanh activation, and sigmoid recurrent activation. The first three layers return their full output sequences and the fourth returns only its final hidden state, which the output layer maps to the prediction. Input weight matrices use Glorot uniform initialization and recurrent matrices are initialized orthogonally \cite{Orthogonal_initializer}.

\begin{figure}
    \includegraphics[width=\linewidth]{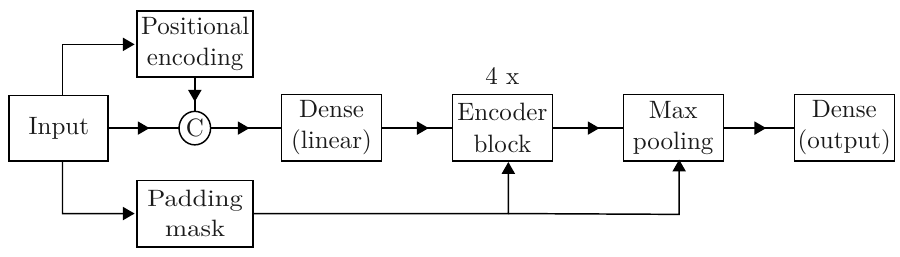}
    \caption{\label{fig:Transformer_architecture} Transformer architecture. The positional encoding is concatenated ($\copyright$) to the input trajectory points as a second feature channel, a linear dense layer embeds each entry into $d\sub{model}=64$ dimensions, and the result passes through four identical encoder blocks \cite{attention_is_all_you_need} followed by a masked max pooling along the time axis. The padding mask, constructed from the input, is supplied to every encoder block and to the pooling. The output layer is a dense layer with four units and sigmoid activation. The multi-head attention uses $8$ heads and receives the padding mask. The feedforward sub-block expands to $d\sub{ff}=128$ with ReLU activation and projects back to $d\sub{model}$ with no activation.}
\end{figure}

\textbf{Transformer:} (Fig.~\ref{fig:Transformer_architecture}) A linear positional encoding $\rho_t=t/(T-1)$, with $T=167$ for $t\sub{step} = 5$, is concatenated to the trajectory as a second feature channel before embedding into $d\sub{model} = 64$ dimensions. The embedding differs from the original transformer \cite{attention_is_all_you_need}, which mapped discrete tokens as opposed to our sequence of continuous scalars, so the embedding reduces to a linear layer applied at each time index. Each encoder block uses multi-head self-attention, where the queries, keys, and values are all derived from the same input sequence, each with per-head dimension 8, and the concatenated head outputs are projected back to $d\sub{model}$ within the attention operation itself. The padding mask is applied to both query and key axes and to max pooling, where padded entries receive a large negative bias before taking the maximum along the time axis. No dropout is used.

\begin{table*}
   \centering
   \begin{tabular}{lcccccccc}
     \hline
     Model & $t_{\mathrm{step}}$ & Input length & Batch size & Initial LR & Constant epochs & Decay per epoch & Weight decay & Patience \\
     \hline
     DNN         & 30 & 28  & 512 & $10^{-3}$ & 1000 & 0.995 & 0.001 & 100 \\
     CNN         & 15 & 56  & 512 & $10^{-2}$ & 200  & 0.99  & 0     & 30  \\
     RNN         & 5  & 167 & 256 & $10^{-3}$ & 150  & 0.99  & 0.05  & 20  \\
     Transformer & 5  & 167 & 256 & $10^{-3}$ & 100  & 0.99  & 0.25  & 15  \\
     \hline
   \end{tabular}
   \caption{\label{tab:training_hyperparams} Training settings of the four networks. The learning rate (LR) is held constant for the number of epochs in the ``Constant epochs'' column and then multiplied by the ``Decay per epoch'' factor at each subsequent epoch. Weight decay is the decay coefficient of AdamW, with decay moments ($\beta_1, \beta_2)=(0.99,0.999)$ \cite{AdamW}. Patience is the early-stopping window in epochs, monitoring the validation loss. Hyperparameters have been adjusted to obtain the lowest validation error. The DNN and CNN were trained on CPUs and the RNN and transformer on a P100 GPU, each in under 8 minutes.}
\end{table*}

\textbf{Ensemble:} The ensemble model combines the four NN inferences using a weighted fit. For each of the $i$ control parameters in $\hat{\theta}$, the ensemble prediction is $\hat{\theta}_i = \sum_{j=1}^{4} w_{ij}\,\hat{\theta}_{ij}$, where $j$ indexes the four NN models. The weights $w_{ij}$ are fit independently for each label by minimizing the MSE for each component of $\hat{\theta}$ to be minimized across the validation set,
\begin{equation}
    \textrm{MSE}_i= \frac{1}{500}\sum_{s=1}^{500} \left( \sum_{j=1}^4 w_{ij}\,\hat{\theta}_{ij}^{(s)} - \theta_i^{(s)} \right)^2,
    \label{eqn:ensemble_mse}
\end{equation}
under the constraints $w_{ij} \ge 0$ and $\sum_{j} w_{ij} = 1.$ $\hat{\theta}_{ij}^{(s)}$ is model $j$'s prediction of the $i^\textrm{th}$ control parameter for validation sample $s$, and $\theta_i^{(s)}$ is the true label. MSE$_i$ is minimized with respect to the weights. We use the sequential least-squares quadratic programming (SLSQP) to optimize the ensemble weights \cite{SLSQP}. 

Table~\ref{tab:model_errors} shows the training errors of the NNs and optimized ensemble.

\begin{table}
   \begin{tabular}{lccc}
   \hline
   Model & Training MSE & Validation MSE & Test MSE \\
   \hline
   DNN          & 0.023 & 0.028 & 0.030 \\
   CNN          & 0.013 & 0.016 & 0.019 \\
   RNN          & 0.002 & 0.006 & 0.007 \\
   Transformer  & 0.005 & 0.007 & 0.008 \\
   Ensemble     & --    & 0.005 & 0.006 \\
   \hline
   \end{tabular}
   \caption{\label{tab:model_errors} Mean squared error (MSE) of the normalized target parameters $\theta$ for the four NNs and the NN ensemble, on the training, validation, and test sets. The ensemble weights are fit on the validation set.}
\end{table}

\section{Nelder-Mead optimization\label{app:optimization}}

For $N>1$, lifetime $\tau^*$ is divided into equal intervals, and each stage is initialized from the model prediction for $G$ rather than the optimized lower-$N$ solution, which may lie in an unfavorable local basin. Moreover, the model prediction typically matches the target wall at early times and deviates later in trajectories as slight parameter imperfections propagate; thus higher-$N$ refinement preserves this early agreement while correcting later deviations through additional gradients and intervals.

The NM algorithm is unconstrained, so the physically bounded parameters are mapped to unconstrained parameters using a logit function. Physical parameter ranges are given in Table~\ref{tab:params}. In the multi-stage extension, we optimize the interval durations $I_1,\ldots,I_N$ rather than the switching times directly. The durations are constrained to be positive and sum to $\tau^*$, which is enforced through the softmax parametrization,
\begin{equation}
    I_k = \frac{e^{v_k}}{\sum_{j=1}^{N} e^{v_j}} \tau^*,
\end{equation}
for $k = 1,\ldots,N$ where $v_k = \ln (I_k/I_N)$. The constraint means there are $N$ independent gradients $G_k$ and $N-1$ independent intervals $v_k$. The unconstrained parameter vector optimized by the NM algorithm is $\theta' = (z_0, c', p_L', p_R', G_1',\ldots,G_N', v_1,\ldots,v_{N-1} )$ where the primed quantities are the logit-space variables, save that $z_0$ is fixed as described in Sec.~\ref{sec:ML}. For $N=1$, the $v$--block is absent and a single gradient is applied over the full target lifetime. 

During optimization, one interval $I_i$ ($i\neq N$) is lengthened while the others are reduced proportionally to preserve $\sum_k I_k=\tau^*$, which changes several softmax variables. The perturbation sizes for NM simplex initialization are chosen empirically. 

\bibliography{MLInversePaper}
\end{document}